\documentclass[aps,prl,twocolumn,reprint,superscriptaddress,amsmath,amssymb,floatfix]{revtex4-2}

\usepackage[scaled=0.98]{XCharter}
\usepackage[xcharter,scaled=1.05,smallerops,upint,vvarbb,alty]{newtxmath}
\usepackage{microtype}

\usepackage{graphicx}
\usepackage{booktabs}
\usepackage{bm}
\usepackage{xcolor}
\usepackage{tikz}
\usepackage[colorlinks=true,allcolors=blue!60!black]{hyperref}

\newcommand{\ord}{\operatorname{ord}}
\newcommand{\E}{\mathrm{E}}

\begin{document}

\title{Critical Points and Asymptotic Expansions of Feynman Integrals}

\author{Pavel P. Novichkov}
\email{pavel.novichkov@ugent.be}
\affiliation{Department of Physics and Astronomy, Ghent University, 9000 Ghent, Belgium}

\begin{abstract}
  Asymptotic expansions of Feynman integrals are commonly computed with the method of regions, but finding all regions remains an open problem in general.
  We propose that regions correspond to groups of critical points of the Lee--Pomeransky integrand with the same scaling in the expansion parameter.
  Since critical points are solutions of a polynomial system, all regions can be found systematically.
  For each region, the scaling gives the leading power of its contribution, and the number of critical points equals that of its master integrals.
  Regions hidden from the Newton polytope, such as potential, Glauber and Landshoff ones, correspond to critical points that approach solutions of the Landau equations.
  We confirm the proposal in examples with massive, massless and linear propagators, against differential equations up to two loops and known expansions up to three loops.
\end{abstract}

\maketitle

\section{Introduction}
Asymptotic expansions appear throughout theoretical physics~\cite{Bender:1999box}.
In perturbative quantum field theory they are indispensable: Feynman integrals typically depend on several masses and kinematic invariants, and exact results quickly go out of reach as the number of loops and scales grows.
Expanding in small ratios of these scales reduces a multiscale problem to integrals with fewer scales, while retaining the logarithmic and power-law dependence on the expansion parameter~\cite{Smirnov:2002pj,Smirnov:2012gma}.
Many results of precision collider phenomenology rely on such expansions, from heavy-top and threshold expansions in Higgs physics to the high-energy behavior of electroweak corrections~\cite{Spira:2016ztx,Denner:2019vbn,Heinrich:2020ybq}.
Asymptotic expansions also supply the boundary conditions for the differential equations and auxiliary-mass-flow methods used to evaluate Feynman integrals analytically or numerically~\cite{Henn:2014qga,Abreu:2022mfk,Liu:2017jxz,Liu:2022chg}.

The standard tool to compute such expansions is the method of regions~\cite{Beneke:1997zp,Smirnov:2002pj,Smirnov:2012gma,Jantzen:2011nz,Smirnov:2021dkb}, also known as expansion by regions.
In this method, one splits the integration domain into \emph{regions}, in which the integrand has a definite scaling with the small parameter, expands the integrand in each region, integrates every term of the expansion over the whole domain in dimensional regularization, and sums the contributions of all regions.
Proofs of this prescription exist only in Euclidean kinematics~\cite{Smirnov:2021dkb,Semenova:2018cwy,Poldaru:2026qbj}, and its general derivation relies on conditions that have to be verified case by case~\cite{Jantzen:2011nz}, but it has been applied successfully in numerous calculations.
The regions often have a physical meaning of their own: in effective field theories for heavy-quark, quarkonium, and soft-collinear physics, those that are integrated out give the matching coefficients~\cite{Manohar:2018aog,Pineda:2011dg,Becher:2014oda}, and in gravitational-wave physics, the post-Newtonian and post-Minkowskian expansions separate potential from radiation regions~\cite{Porto:2016pyg,Bjerrum-Bohr:2022blt,Buonanno:2022pgc}.

To apply the method, one has to know all regions of a given integral in a given limit, yet there is no general procedure to find them.
This task simplifies in parametric representations, where a region is a scaling of the integration variables by powers of the small parameter.
The geometric approach~\cite{Pak:2010pt,Semenova:2018cwy,Heinrich:2021dbf,Gardi:2022khw,Ma:2023hrt} reads off these scalings from the facets of a Newton polytope, which encodes the exponents of the monomials in the integrand polynomials.
In Euclidean kinematics, where all monomials enter with the same sign, the facets give all the regions~\cite{Pak:2010pt,Semenova:2018cwy}.
In Minkowski kinematics, however, monomials of opposite sign can cancel, which the exponents alone do not show.
Such cancellations give rise to \emph{hidden regions}~\cite{Gardi:2024axt}, such as the potential region at threshold~\cite{Beneke:1997zp}, the Glauber region~\cite{Jantzen:2012mw}, and Landshoff regions~\cite{Landshoff:1974ew,Gardi:2024axt}.

Hidden regions have been exposed by changes of variables that resolve the cancellations~\cite{Jantzen:2012mw,Ananthanarayan:2018tog}, and by dissecting the integration domain~\cite{Gardi:2024axt} at solutions of the Landau equations~\cite{Landau:1959fi}.
Building on this idea, the Hidden Region Finder (HRF)~\cite{Chen:2026dnj,Gardi:2026mcx} searches for candidate hidden regions and certifies each of them by dissection.
However, to show that no region is missing, such a search has to exhaust all candidate cancellations~\cite{Gardi:2026mcx}.
Moreover, HRF assumes massless propagators, while internal masses, as in heavy-quark pair production near threshold, allow new patterns of cancellation~\cite{Gardi:2026mcx}, and so do propagators linear in the loop momentum, as in the post-Minkowskian expansion.

In this paper, we approach this problem by counting master integrals.
The method of regions expands the whole family of integrals with the same propagators, so each region should account for some of the master integrals of the family, and a list of regions is complete once all of them are accounted for.
The number of master integrals equals the number of critical points of the integrand in the Lee--Pomeransky (LP) representation~\cite{Lee:2013hzt,Bitoun:2017nre,Mastrolia:2018uzb}.
As the small parameter goes to zero, each critical point scales as a power of it, and we propose that those with the same scaling correspond to a region: their scaling gives the power with which the region contributes, and their number gives the number of its master integrals.
This reproduces the regions of the geometric approach, while the critical points of hidden regions are trapped at solutions of the Landau equations.
Since the construction makes no assumptions about the propagators, it covers massive and linear ones as well.
We confirm the proposal in examples, against the differential equations of the integrals up to two loops and against known expansions up to three loops.

The paper is organized as follows.
We first recall how critical points count master integrals, and argue that regions correspond to groups of critical points.
We then formulate the proposal and discuss the regions that the Newton polytope sees, those that it misses, and which of the latter can contribute to the Feynman integral itself.
Finally, we illustrate the proposal with the bubble near threshold, describe our implementation and checks, and conclude.

While completing this work, the author became aware of independent related work by K.~Benedek, G.~Crisanti, F.~Herzog, and E.~Ungar.
We have coordinated the submission of the two papers.

\section{Setup}
\label{sec:setup}
Consider an $\mathrm{L}$-loop Feynman integral with $\E$ propagators raised to powers $\nu_e$ in $d$ dimensions, whose kinematics depend on a small parameter $\lambda$.
In the LP representation~\cite{Lee:2013hzt}, the scalar integral, the one with unit numerator, reads (up to an irrelevant prefactor)
\begin{equation}
  \label{eq:LP}
  I_\nu(\lambda) = \int_{\mathbb{R}_+^{\E}} \prod_{e=1}^{\E} \frac{\mathrm{d}x_e}{x_e}\, \Phi,
  \qquad
  \Phi = x^\nu\, G(x;\lambda)^{-d/2},
\end{equation}
where the $x_e$ are the \emph{edge parameters}, one for each edge $e$ of the Feynman graph; $G = \sum_\alpha c_\alpha(\lambda)\,x^\alpha$ is the LP polynomial, and $\Phi$ is called the \emph{twist}.
(Here and in what follows, we use multi-index notation for exponents, $x^\nu = \prod_e x_e^{\nu_e}$.)
An integral with a non-trivial numerator is a linear combination of scalar integrals with $\nu_e$ and $d/2$ shifted by integers~\cite{Tarasov:1996br}.
The integrals with the same propagators, any numerators, and powers and dimension shifted in this way form an \emph{integral family}.

Integration-by-parts (IBP) identities~\cite{Chetyrkin:1981qh,Tkachov:1981wb} relate integrals of a family, so that a finite set of them, the \emph{master integrals}, spans the whole family.
For generic $\nu$ and $d$, the number $N$ of master integrals, counted without symmetry identifications, equals the number of \emph{critical points} of $\log\Phi$~\cite{Lee:2013hzt,Bitoun:2017nre,Mastrolia:2018uzb,Huh:2013}, which are the solutions of
\begin{equation}
  \label{eq:crit}
  \nu_e = \frac{d}{2}\,\frac{x_e\,\partial_e G}{G},\qquad e = 1,\dots,\E,
\end{equation}
with all $x_e\neq0$ and $G\neq0$; moreover, these critical points are isolated and non-degenerate~\cite{Huh:2013}.

From now on, we assume that $\nu$ and $d$ are generic in this sense, that is, we use analytic regularization in addition to dimensional regularization.
This is not merely a technical convenience: dimensional regularization alone may fail to regularize the contributions of individual regions, and the method of regions then requires analytic regularization as well~\cite{Smirnov:2021dkb}.

\section{Scaling of critical points}
\label{sec:critical}
The method of regions applies to any numerator and to any powers $\nu_e$ and dimension $d$, so it expands all integrals of a family.
In each region, the leading-order integrand, written in suitable variables, has the same form as the original one, but with a different polynomial in place of $G$.
Therefore, the integrals of a region $R$ form a family of their own, with $N_R$ master integrals, which are again counted by critical points.
Moreover, different regions contribute different powers of $\lambda$, which cannot mix.
This suggests that i) the method of regions splits the integral family, as a linear space, into subspaces of dimension $N_R$; ii) the $N$ critical points of the family split into groups of $N_R$, one for each region, based on their scaling as $\lambda \to 0$; iii) their limits become the critical points of the region integrals, so that
\begin{equation}
  \label{eq:sumrule}
  N = \sum_R N_R .
\end{equation}
(Here we consider the integrands modulo IBP identities, regardless of the integration domain; for the domain $\mathbb{R}_+^{\E}$ of the Feynman integral, some of the regions may not contribute, as we discuss below.)

Which power of $\lambda$ does a critical point contribute?
To estimate it, recall that the critical points are algebraic functions of $\lambda$, so each of them is a Puiseux series,
\begin{equation}
  \label{eq:Puiseux}
  x_e(\lambda) = \lambda^{w_e} y_e(\lambda), \qquad y_e(\lambda) = y^0_e\,\bigl(1 + o(1)\bigr),
\end{equation}
with $y^0_e \neq 0$ and $w_e \in \mathbb{Q}$; we call $w$ the \emph{weight} of a critical point.
The critical point $x(\lambda)$ is the saddle of a \emph{Lefschetz thimble} $\mathcal{J}$, the cycle of steepest descent through it.
For generic $\nu$ and $d$, the $N$ thimbles form a basis of domains over which $\Phi$ can be integrated~\cite{Hannesdottir:2022bmo}, and each thimble integral is naturally interpreted as the contribution of its critical point to the integral.

The saddle-point approximation estimates the thimble integral as
\begin{equation}
  \label{eq:saddle}
	\int_{\mathcal{J}} \prod_e\frac{\mathrm{d}x_e}{x_e}\, \Phi \sim (2 \pi)^{\E/2} \left. \frac{\Phi}{\det(-H)^{1/2}} \right|_{x = x(\lambda)},
\end{equation}
where $H$ is the Hessian of $\log\Phi$ with respect to $\log x$.
This approximation becomes exact in the \emph{large-$\epsilon$} (\emph{high-energy}) limit $\nu \to \infty$, $d \to \infty$, $\nu / d = \mathrm{const}$~\cite{Mizera:2019vvs,Brunello:2026vij,Matsubara-Heo:2023ylc}, which leaves the critical points unchanged.
Motivated by Eq.~\eqref{eq:saddle}, we characterize each critical point by two numbers in addition to the weight~$w$: the order $g = \ord_\lambda G(x(\lambda))$ of $G$ at the critical point, where $\ord_\lambda$ denotes the leading power of $\lambda$, and $h = \ord_\lambda\det H(x(\lambda))$.
This gives a heuristic estimate of the power of $\lambda$ that the critical point carries,
\begin{equation}
  \label{eq:mu}
  \mu = \langle \nu, w\rangle - \frac{d}{2}\, g - \frac{h}{2}.
\end{equation}
Here, the first two terms give the power counting of the integrand at the saddle, while $-h/2$ accounts for the width of the saddle in the measure $\prod_e \mathrm{d}x_e/x_e$.
Since $\nu$ and $d$ are generic, critical points carrying the same exponent $\mu$ are those with equal $(w,g,h)$.

\section{Regions from critical points}
\label{sec:regions}
We are now ready to formulate our proposal.
\emph{The critical points with equal $(w,g,h)$ form classes, and these classes correspond to the regions $R$ of the expansion of the family.
Region $R$ contributes to every integral of the family a series that starts at $\lambda^{\mu_R}$, with $\mu_R$ given by Eq.~\eqref{eq:mu}, and the number $N_R$ of critical points in the class is the number of master integrals of the region.}

To compare the classes with the known regions, consider the integrand under the scaling $x = \lambda^w y$ of a class.
The dominant monomials of $G = \sum_\alpha c_\alpha(\lambda)\,x^\alpha$ are those that minimize $\alpha_0 + \langle\alpha,w\rangle$, where $\alpha_0 = \ord_\lambda c_\alpha(\lambda)$:
\begin{equation}
  \label{eq:initial}
  G(\lambda^w y;\lambda) = \lambda^{g_w}\bigl(G_w(y) + o(1)\bigr),
\end{equation}
where $g_w = \min_\alpha\bigl(\alpha_0 + \langle\alpha,w\rangle\bigr)$ is the order of the dominant monomials, and $G_w$ collects these monomials, each with the leading coefficient of its $c_\alpha$.
At a critical point of the class, $y(\lambda) = \lambda^{-w}x(\lambda)\to y^0$, and Eq.~\eqref{eq:initial} gives
\begin{equation}
  \label{eq:twoval}
  g \ge g_w,\qquad\text{with equality unless}\quad G_w(y^0) = 0 .
\end{equation}
That is, $g$ exceeds the power counting $g_w$ of the dominant monomials when these monomials cancel at the limit $y^0$ of the critical point.

Let us first consider classes with $g = g_w$.
Substituting $x = \lambda^w y$ into Eq.~\eqref{eq:crit} and keeping the leading terms shows that the limits $y^0$ are critical points of the twist $y^\nu G_w^{-d/2}$.
Conversely, since the critical points of this twist are non-degenerate for generic $\nu$ and $d$, each of them lifts to a unique critical point of $\Phi$.
For the same reason, $h = 0$, and Eq.~\eqref{eq:mu} reduces to the standard power counting $\langle\nu,w\rangle - \tfrac d2 g_w$.

To see which weights occur, consider the Newton polytope of $G$, which is the convex hull of the points $(\alpha_0, \alpha)\in\mathbb{R}^{\E+1}$, one for each monomial $c_\alpha x^\alpha$.
The dominant monomials of $w$ lie on the lower face of the polytope with the inward normal $(1,w)$; we call $G_w$ the \emph{face polynomial} and $y^\nu G_w^{-d/2}$ the \emph{face twist}.
The face twist has critical points only if the face is a \emph{facet}, that is, a face of dimension $\E$: otherwise, its exponents lie in a hyperplane $\langle u,\alpha\rangle = b$, so that the face twist is homogeneous of degree $\langle u,\nu\rangle - \tfrac d2 b$ under $y_e\to t^{u_e}y_e$; for generic $\nu$ and $d$, this degree is non-zero, so there are no critical points, and the integral of the face twist is scaleless~\cite{Pak:2010pt,Lee:2013mka}.
Hence, the classes with $g = g_w$ correspond to the facet regions of the geometric approach~\cite{Pak:2010pt,Semenova:2018cwy}, and we call them \emph{facet classes}.

Consider now classes with $g > g_w$.
By Eq.~\eqref{eq:twoval}, the dominant monomials cancel at $y^0$.
Their derivatives cancel as well, since Eq.~\eqref{eq:crit} gives $y_e\partial_e G_w = \tfrac{2\nu_e}{d}\,G_w$ at $y = y^0$, so that
\begin{equation}
  \label{eq:pinch}
  G_w(y^0) = 0,\qquad \partial_e G_w(y^0) = 0, \qquad e = 1,\dots,\E.
\end{equation}
These are the Landau equations~\cite{Landau:1959fi} of the face polynomial (see Ref.~\cite[Sec.~4.2]{Sturmfels:2026ypb} for a similar argument), and $y^0$ is a pinch, a singular point of the hypersurface $G_w = 0$.
Such pinches give rise to hidden regions~\cite{Gardi:2024axt,Gardi:2026mcx}, so we call these classes \emph{hidden}.

How many critical points belong to hidden classes?
As we have seen, the facet class of weight $w$ has as many critical points as its face twist; we denote this number by $N_w$.
All other critical points belong to hidden classes, and their number is
\begin{equation}
  \label{eq:deficit}
  N_{\text{hidden}} = N - \sum_{\text{facets } w} N_w .
\end{equation}
According to our proposal, this is also the number of master integrals that the hidden regions carry together.
To find it, we only need to count the critical points of $\Phi$ and of the face twists, without following them as $\lambda\to0$.

Unlike a facet class, a hidden class does not directly give the scaling of its region.
Since the dominant monomials cancel at the pinch, the region is a scaling not of the edge parameters themselves, but of new variables that resolve this cancellation~\cite{Jantzen:2012mw}.
For massless propagators, HRF constructs such variables systematically~\cite{Gardi:2026mcx}.
A hidden class provides the input for this construction: in the language of HRF, $w$ is the region vector, $G_w$ is the superleading sector, $g - g_w$ is the depth of the cancellation, and $y^0$ is a point of the cancellation locus.
Thus, following the $N$ critical points replaces the exhaustive search for candidate cancellations.

So far, we considered the whole family, regardless of the integration domain.
The Feynman integral itself is taken over $\mathbb{R}_+^{\E}$ with the $i0$ prescription, and some of the hidden regions may be absent from its expansion.
A necessary condition for a hidden region to contribute is that its pinch lies in the integration domain: the Landau equations~\eqref{eq:pinch} must have a solution with all edge parameters positive~\cite{Chen:2026dnj,Gardi:2026mcx}.
This is the usual condition for a Landau singularity to appear on the physical sheet, known as $\alpha$-positivity~\cite{Hannesdottir:2022bmo}.
However, Eq.~\eqref{eq:crit} constrains $y^0$ beyond the Landau equations~\eqref{eq:pinch}, so we expect a stronger condition to hold: a hidden region contributes only if, for some generic $\nu$ and $d$, its class contains a critical point whose limit $y^0$ has only positive components.
We call such classes \emph{positive} (a similar criterion identifies $\alpha$-positive singularities~\cite[Sec.~4.3]{Sturmfels:2026ypb}).
Facet classes are always positive, since by Eq.~\eqref{eq:crit} a generic positive $y$ is a critical point of the face twist for some generic $\nu$.
If all coefficients of $G$ have the same sign, no hidden class is positive, and the facet regions suffice~\cite{Semenova:2018cwy}.

\section{Example}
\label{sec:example}
To illustrate the proposal, let us consider the simplest integral with a hidden region: the one-loop bubble near threshold, where the hidden region is the potential one~\cite{Jantzen:2012mw}.
For propagators of equal mass $m = 1$ and external momentum $q$ with $q^2 = 4 - 4\lambda$, the LP polynomial reads
\begin{equation}
  \label{eq:bubble}
  G = x_1 + x_2 + (x_1 - x_2)^2 + 4\lambda\,x_1x_2 .
\end{equation}

We start with the critical points.
Their scaling is the same for all generic powers, so we set $\nu_1 = \nu_2 = \nu$ for simplicity.
The difference of the two equations~\eqref{eq:crit} then factorizes, $(x_1-x_2)(1+2x_1+2x_2) = 0$, while their sum gives $G = \tfrac{d}{2(d-2\nu)}\,(x_1+x_2)$.
Hence, there are two critical points with
\begin{equation}
  x_1 + x_2 = -\frac12,\qquad (x_1-x_2)^2 = \frac{d-4\nu}{4(d-2\nu)} + O(\lambda),
\end{equation}
and one with
\begin{equation}
  x_1 = x_2 = \frac{4\nu-d}{4(d-2\nu)}\,\lambda^{-1}.
\end{equation}
Their total number is $N = 3$, as many as there are master integrals: the bubble and its two tadpoles, counted without symmetry identifications.
As $\lambda\to0$, the first two stay finite, with $w = (0,0)$, $g = 0$ and $h = 0$, while the third one runs off to infinity, with $w = (-1,-1)$, $g = -1$ and $h = -1$.
Therefore, the critical points form two classes, with $N_R = 2$ and $N_R = 1$.

\begin{figure}[t]
  \centering
  \begin{tikzpicture}[scale=1.45]
    \fill[blue!8] (1,0) -- (2,0) -- (0,2) -- (0,1) -- cycle;
    \draw[->] (-0.1,0) -- (2.7,0) node[right] {$\alpha_1$};
    \draw[->] (0,-0.1) -- (0,2.6) node[above] {$\alpha_2$};
    \draw[thick] (0,1) -- (1,0) -- (2,0);
    \draw[thick] (0,1) -- (0,2);
    \draw[line width=1.6pt, red!70!black] (2,0) -- (0,2);
    \foreach \p in {(1,0),(2,0),(0,1),(0,2),(1,1)} \fill \p circle (1.4pt);
    \node[below] at (1,0) {$x_1^{\vphantom{2}}$};
    \node[below] at (2,0) {$x_1^2$};
    \node[left] at (0,1) {$x_2$};
    \node[left] at (0,2) {$x_2^2$};
    \node[above right] at (1,1) {$(4\lambda-2)\,x_1x_2$};
    \draw[->, red!70!black] (0.5,1.5) -- (0.2,1.2) node[midway, below right, inner sep=1pt] {$w$};
  \end{tikzpicture}
  \caption{Newton polytope of the bubble near threshold.
    It lies in the plane $\alpha_0 = 0$, so its only facet (face of dimension $\E = 2$) is the whole polytope.
    The red edge is the face with inward normal $w = (-1,-1)$.}
  \label{fig:bubble}
\end{figure}
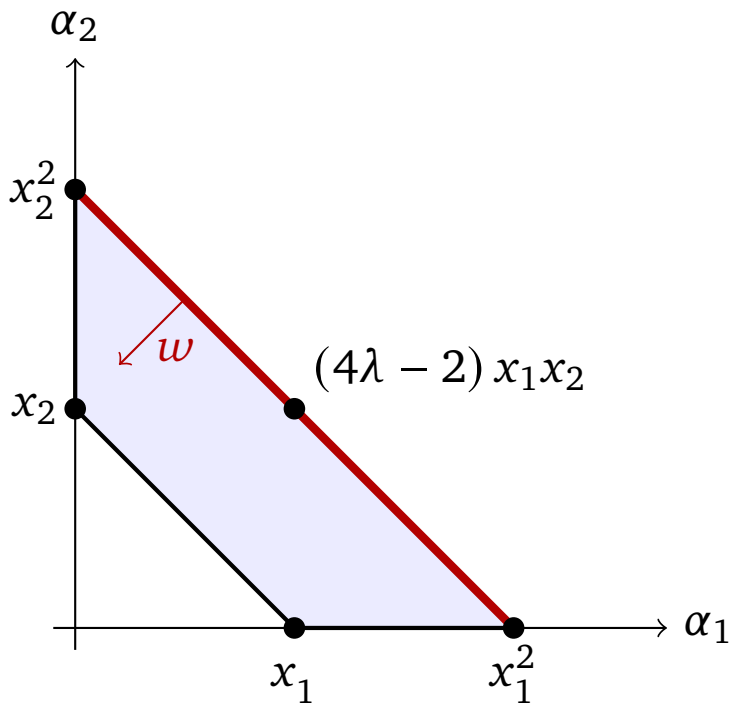

Consider the first class.
For $w = (0,0)$, all monomials of $G$ are dominant, so that $g_w = 0$, and the face polynomial $G_w = y_1 + y_2 + (y_1-y_2)^2$ is $G$ at threshold.
Since $g = g_w$, this is a facet class (Fig.~\ref{fig:bubble}).
It corresponds to the hard region: Eq.~\eqref{eq:mu} gives $\mu = 0$, and the region integral is the bubble at threshold.
IBP reduction leaves two master integrals, the tadpoles, in agreement with $N_R = 2$.

Since the polytope has only one facet, Eq.~\eqref{eq:deficit} gives $N_{\text{hidden}} = 3 - 2 = 1$, so the third critical point must form a hidden class.
Indeed, for $w = (-1,-1)$ we have
\begin{equation}
  G(\lambda^{-1}y;\lambda) = \lambda^{-2}\,(y_1-y_2)^2 + \lambda^{-1}\,(y_1 + y_2 + 4y_1y_2),
\end{equation}
so that $G_w = (y_1-y_2)^2$ and $g_w = -2 < g$.
The dominant monomials cancel at the limit $y^0_1 = y^0_2$ of the critical point, which solves the Landau equations~\eqref{eq:pinch}.
This limit is positive if, for example, $d/4 < \nu < d/2$, so the class is positive, as expected for a region that contributes to the Feynman integral.
Equation~\eqref{eq:mu} gives $\mu = 1/2 - \epsilon$ for unit powers in $d = 4 - 2\epsilon$.
This is the exponent of the potential region~\cite{Jantzen:2012mw}, for which IBP reduction gives a single master integral, in agreement with $N_R = 1$.

\section{Implementation and checks}
\label{sec:checks}
The bubble is simple enough to be treated analytically, but this is difficult to do in general, so we follow the critical points numerically instead.
Throughout the computation, we keep $\nu$ and $d$ fixed at generic real values, and all kinematic parameters other than $\lambda$ at some values in the regime of interest.
We first find all critical points at some $\lambda = \lambda_0$ by polyhedral homotopy continuation~\cite{Breiding:2018}, which finds all isolated solutions of a system of polynomial equations.
Then we follow each of them along the straight line from $\lambda_0$ to $0$; for a generic complex $\lambda_0$, the critical points do not collide on the way.

According to Eq.~\eqref{eq:Puiseux}, $\log x_e$ becomes linear in $\log\lambda$ as $\lambda\to0$, with slope $w_e$; likewise, the slopes of $\log G$ and $\log\det H$ tend to $g$ and $h$.
Hence, we follow the critical points in the variables $\log x_e$ and read off $(w,g,h)$ from the slopes, similarly to Ref.~\cite[Sec.~8]{Agostini:2021rze}.
(This requires high-precision arithmetic, since the dominant monomials of hidden classes cancel ever more closely as $\lambda\to0$.)
To convert the numerical slopes into exact rational numbers, we need to know their denominators.
These follow from Puiseux's theorem~\cite[Ch.~8, Sec.~2.3]{Ahlfors:1979}: carrying $\lambda$ once around zero permutes the critical points, and the $q$ points of each cycle of this permutation are the branches of a single series in $\lambda^{1/q}$.
Therefore, their $w$, $g$ and $h$ are multiples of $1/q$, and we round the slopes accordingly.
Finally, we group the critical points with equal $(w,g,h)$ into classes and, as a consistency check, verify that each facet class has as many critical points as its face twist.

It remains to find out which hidden classes are positive, that is, have a positive limit $y^0$ for some generic $\nu$ and $d$, not necessarily for those fixed above.
(The kinematic parameters stay fixed, as the class positivity may depend on these values.)
By Eq.~\eqref{eq:crit}, any linear combination of $G$ and $x_e\,\partial_e G$ is proportional to $G$ at the critical points, so its leading terms under the scaling $x = \lambda^w y$ must cancel at $y^0$ if their order is below $g$.
If their coefficients have the same sign, this is impossible for a positive $y^0$, so the class is not positive; we search for such a combination by linear programming, as in Ref.~\cite[Sec.~IV\,B]{Gambuti:2023eqh}.
Otherwise, we take $x = \lambda^w y$ at a small $\lambda > 0$, with $y$ close to a positive solution of the Landau equations~\eqref{eq:pinch}, and find the $\nu$ for which $x$ is a critical point from Eq.~\eqref{eq:crit}.
If this critical point, followed to $\lambda\to0$, ends up in the class with a positive limit, the class is positive.

We applied this algorithm to the families listed in Table~\ref{tab:examples}, from one to three loops, with massive, massless and linear propagators.
The largest family, with ten edge parameters and 113 critical points, takes about six minutes on 32 cores.
The code is available at \href{https://github.com/PavelNovichkov/CriticalPointRegions.jl}{\nolinkurl{github.com/PavelNovichkov/CriticalPointRegions.jl}}.

\begin{table*}[t]
  \caption{Regions from critical points.
  For each family and limit, $N$ is the number of critical points, and DE tells whether the family is checked against the differential equations.
  Each row is a class of critical points, with the usual name of the corresponding region (if any), its exponent $\mu$, Eq.~\eqref{eq:mu}, at $\nu_e = 1$, $d = 4-2\epsilon$, and its number $N_R$ of master integrals; $4\times2$ denotes four classes with two master integrals each, related by symmetries of the graph and its kinematics (permutations of the edge parameters that leave $G$ invariant).
  Their exponents coincide at $\nu_e = 1$, but differ for generic $\nu$.
  }
  \label{tab:examples}
  \begin{ruledtabular}
  \begin{tabular}{llrclcrcc}
    family & limit & $N$ & DE & name & $\mu$ & $N_R$ & hidden & positive \\
    \hline
    one-loop bubble $(m,m)$~\cite{Jantzen:2012mw} & $q^2\to4m^2$ & 3 & $\checkmark$ & hard & $0$ & $2$ & $\times$ & $\checkmark$ \\
     &  &  &  & potential & $1/2-\epsilon$ & $1$ & $\checkmark$ & $\checkmark$ \\
    \midrule
    two-loop $I_2$ $(m,m,m,m,0)$~\cite{Beneke:1997zp} & $q^2\to4m^2$ & 15 & $\checkmark$ & hard & $0$ & $8$ & $\times$ & $\checkmark$ \\
     &  &  &  & hard-potential & $1/2-\epsilon$ & $2\times2$ & $\checkmark$ & $\checkmark$ \\
     &  &  &  & potential-potential & $-2\epsilon$ & $1$ & $\checkmark$ & $\checkmark$ \\
     &  &  &  & potential-ultrasoft & $1/2-3\epsilon$ & $2$ & $\checkmark$ & $\checkmark$ \\
    \midrule
    one-loop pentagon~\cite{Jantzen:2012mw} & $m^2/Q^2\to0$ & 9 & $\checkmark$ & hard & $0$ & $4$ & $\times$ & $\checkmark$ \\
     &  &  &  & collinear & $-1-\epsilon$ & $2\times2$ & $\times$ & $\checkmark$ \\
     &  &  &  & Glauber & $-2-\epsilon$ & $1$ & $\checkmark$ & $\checkmark$ \\
    \midrule
    three-loop $G_{\bullet\bullet}$~\cite{Gardi:2024axt} & $p_1^2\to0$ & 45 & $\times$ & hard & $0$ & $18$ & $\times$ & $\checkmark$ \\
     &  &  &  & collinear & $-\epsilon$ & $18$ & $\times$ & $\checkmark$ \\
     &  &  &  & collinear & $1-3\epsilon$ & $2\times1$ & $\times$ & $\checkmark$ \\
     &  &  &  & soft & $-6\epsilon$ & $2\times3$ & $\times$ & $\checkmark$ \\
     &  &  &  & Landshoff & $-1/2-3\epsilon$ & $1$ & $\checkmark$ & $\checkmark$ \\
    \midrule
    three-loop $G_{\bullet\bullet}$~\cite{Gardi:2024axt} & $t/s\to0$ & 18 & $\times$ & hard & $0$ & $4$ & $\times$ & $\checkmark$ \\
     &  &  &  & collinear & $-3\epsilon$ & $4\times2$ & $\times$ & $\checkmark$ \\
     &  &  &  & Glauber & $-1-3\epsilon$ & $2$ & $\checkmark$ & $\checkmark$ \\
     &  &  &  & --- & $3\epsilon$ & $2\times2$ & $\checkmark$ & $\times$ \\
    \midrule
    three-loop $G_{tt}$~\cite{Gardi:2024axt} & $t/s\to0$ & 113 & $\times$ & hard & $0$ & $4$ & $\times$ & $\checkmark$ \\
     &  &  &  & --- & $-2-2\epsilon$ & $2\times16$ & $\times$ & $\checkmark$ \\
     &  &  &  & --- & $-2-3\epsilon$ & $4\times8$ & $\times$ & $\checkmark$ \\
     &  &  &  & --- & $-3-4\epsilon$ & $2\times4$ & $\times$ & $\checkmark$ \\
     &  &  &  & --- & $-4-7\epsilon$ & $4\times2$ & $\times$ & $\checkmark$ \\
     &  &  &  & Glauber & $-3-3\epsilon$ & $9$ & $\checkmark$ & $\checkmark$ \\
     &  &  &  & --- & $-2-\epsilon$ & $2\times8$ & $\checkmark$ & $\times$ \\
     &  &  &  & --- & $2+3\epsilon$ & $2\times2$ & $\checkmark$ & $\times$ \\
    \midrule
    two-loop five-point ``Fish''~\cite{Chen:2026dnj} & spacelike coll. & 13 & $\checkmark$ & hard & $0$ & $9$ & $\times$ & $\checkmark$ \\
     &  &  &  & collinear & $-4\epsilon$ & $2$ & $\times$ & $\checkmark$ \\
     &  &  &  & soft-Glauber & $-1-4\epsilon$ & $2$ & $\checkmark$ & $\checkmark$ \\
    \midrule
    two-loop five-point ``Fish''~\cite{Chen:2026dnj} & timelike coll. & 13 & $\checkmark$ & hard & $0$ & $9$ & $\times$ & $\checkmark$ \\
     &  &  &  & collinear & $-4\epsilon$ & $2$ & $\times$ & $\checkmark$ \\
     &  &  &  & --- & $-1-4\epsilon$ & $2$ & $\checkmark$ & $\times$ \\
    \midrule
    one-loop twisted hexagon~\cite{Gardi:2026mcx} & self-crossing & 33 & $\checkmark$ & hard & $0$ & $26$ & $\times$ & $\checkmark$ \\
     &  &  &  & self-crossing & $-1-\epsilon$ & $1$ & $\checkmark$ & $\checkmark$ \\
     &  &  &  & --- & $-1/2$ & $6$ & $\checkmark$ & $\times$ \\
    \midrule
    one-loop soft box~\cite{Parra-Martinez:2020dzs} & $u_1\!\cdot u_2\to1$ & 4 & $\checkmark$ & hard & $0$ & $2$ & $\times$ & $\checkmark$ \\
     &  &  &  & potential & $-1/2$ & $2$ & $\checkmark$ & $\checkmark$ \\
    \midrule
    one-loop soft crossed box~\cite{Parra-Martinez:2020dzs} & $u_1\!\cdot u_2\to1$ & 4 & $\checkmark$ & hard & $0$ & $2$ & $\times$ & $\checkmark$ \\
     &  &  &  & --- & $-1/2$ & $2$ & $\checkmark$ & $\times$ \\
  \end{tabular}
  \end{ruledtabular}
\end{table*}

We test the proposal on these families in two ways.
First, we compare it with the differential equations in $\lambda$, which we derive from IBP relations in the LP representation~\cite{Lee:2014tja,Bitoun:2017nre,Bertolini:2025zud} at generic rational $\nu$ and $d$, without using critical points.
The reduction yields $N$ master integrals, as it must, so the differential equations have $N$ independent solutions.
According to our proposal, each region accounts for $N_R$ of them, with the leading power $\lambda^{\mu_R}$.
To test this, we integrate the differential equations numerically around a small circle about $\lambda = 0$, which gives their monodromy matrix.
A cycle of $q$ critical points, exchanged as $\lambda$ goes around zero, corresponds to $\lambda^{\mu_R}$ times a series in $\lambda^{1/q}$.
Its terms with powers $\mu_R + j/q$ acquire the phase $e^{2\pi i(\mu_R + j/q)}$, so the cycle should give $q$ eigenvalues of the monodromy matrix, one for each $j = 0,\dots,q-1$.
(In Table~\ref{tab:examples}, all cycles have $q = 1$, except in the three classes with $\mu = -1/2$, where $q = 2$.)
For the families marked in Table~\ref{tab:examples}, the eigenvalues agree with this prediction to $10^{-8}$ or better.
Moreover, the monodromy matrix is diagonalizable, so that the solutions contain no logarithms.
Since the differential equations hold for the whole family, this test covers all classes, including those that are not positive and thus should be absent from the expansion of the Feynman integral.
However, it determines the exponents $\mu_R$ only up to integers.

Second, we compare the proposal with known expansions, which test the exponents themselves and cover the three-loop families, where we have not derived the differential equations.
Since facet classes correspond to the regions of the geometric approach in general, the test lies in the hidden classes.
The positive ones correspond to the hidden regions known in the literature and reproduce their exponents.

\section{Conclusions}
\label{sec:conclusions}
In this paper, we proposed to find the regions of a Feynman integral by following the critical points of its LP integrand as the small parameter goes to zero.
The critical points group into classes with a common scaling, and each class corresponds to a region: the scaling gives the leading power with which the region contributes, and the size of the class gives the number of its master integrals.
Facet classes reproduce the regions of the geometric approach, while hidden classes sit at solutions of the Landau equations and locate the hidden regions.
Since the critical points are solutions of a polynomial system, all of them can be found, and all regions with them.
We tested the proposal on families with massive, massless and linear propagators: at one and two loops, the differential equations confirm the numbers of master integrals and the exponents (up to integers), and up to three loops, known expansions confirm the exponents of the hidden regions.

The main open problem is a proof of the proposal, which would also be a step toward a proof of the expansion by regions itself.
Moreover, we expect a hidden region to contribute to the Feynman integral only if its class is positive, but we do not know a general condition that guarantees its contribution.
The proposal also has to be refined in two cases.
If several critical points of a class have the same limit $y^0$, which does not happen in our examples, the saddle-point approximation behind Eq.~\eqref{eq:mu} may fail, and the exponent has to be found differently.
At integer propagator powers, which we excluded by taking $\nu$ generic, different regions can contribute the same powers of $\lambda$, so that the exponents no longer tell them apart.

More broadly, our results illustrate that critical points and Landau singularities complement each other in the study of Feynman integrals.
Multiplied by $G$, Eq.~\eqref{eq:crit} becomes a polynomial system with two kinds of solutions: those with $G\neq0$ are the critical points, while those with $G=0$ solve the Landau equations.
Critical points count the master integrals, and solutions of the Landau equations control the reduction to them~\cite{Coro:2025kha}.
When the kinematics become singular, some critical points turn into solutions of the Landau equations, which tells where the singularities are~\cite{Fevola:2023fzn,Chestnov:2026mpo} and which propagators go on shell there~\cite{Crisanti:2026cuf}.
According to our proposal, the critical points that survive correspond to the hard region of the expansion around the singularity, and the scaling with which the others disappear gives the remaining regions.

\begin{acknowledgments}
The work of Pavel Novichkov was supported by the European Research Council (ERC) under the European Union's Horizon Europe research and innovation program grant agreement 101078449 (ERC Starting Grant MultiScaleAmp).
Views and opinions expressed are however those of the author only and do not necessarily reflect those of the European Union or the European Research Council Executive Agency.
Neither the European Union nor the granting authority can be held responsible for them.
AI assisted with scientific reasoning, drafting, literature synthesis, cross-checks, and code generation.
The author directed and checked the analysis and takes responsibility for the manuscript.
\end{acknowledgments}

\bibliography{references}

\begin{thebibliography}{56}%
\makeatletter
\providecommand \@ifxundefined [1]{%
 \@ifx{#1\undefined}
}%
\providecommand \@ifnum [1]{%
 \ifnum #1\expandafter \@firstoftwo
 \else \expandafter \@secondoftwo
 \fi
}%
\providecommand \@ifx [1]{%
 \ifx #1\expandafter \@firstoftwo
 \else \expandafter \@secondoftwo
 \fi
}%
\providecommand \natexlab [1]{#1}%
\providecommand \enquote  [1]{``#1''}%
\providecommand \bibnamefont  [1]{#1}%
\providecommand \bibfnamefont [1]{#1}%
\providecommand \citenamefont [1]{#1}%
\providecommand \href@noop [0]{\@secondoftwo}%
\providecommand \href [0]{\begingroup \@sanitize@url \@href}%
\providecommand \@href[1]{\@@startlink{#1}\@@href}%
\providecommand \@@href[1]{\endgroup#1\@@endlink}%
\providecommand \@sanitize@url [0]{\catcode `\\12\catcode `\$12\catcode
  `\&12\catcode `\#12\catcode `\^12\catcode `\_12\catcode `\%12\relax}%
\providecommand \@@startlink[1]{}%
\providecommand \@@endlink[0]{}%
\providecommand \url  [0]{\begingroup\@sanitize@url \@url }%
\providecommand \@url [1]{\endgroup\@href {#1}{\urlprefix }}%
\providecommand \urlprefix  [0]{URL }%
\providecommand \Eprint [0]{\href }%
\providecommand \doibase [0]{https://doi.org/}%
\providecommand \selectlanguage [0]{\@gobble}%
\providecommand \bibinfo  [0]{\@secondoftwo}%
\providecommand \bibfield  [0]{\@secondoftwo}%
\providecommand \translation [1]{[#1]}%
\providecommand \BibitemOpen [0]{}%
\providecommand \bibitemStop [0]{}%
\providecommand \bibitemNoStop [0]{.\EOS\space}%
\providecommand \EOS [0]{\spacefactor3000\relax}%
\providecommand \BibitemShut  [1]{\csname bibitem#1\endcsname}%
\let\auto@bib@innerbib\@empty
\bibitem [{\citenamefont {Bender}\ and\ \citenamefont
  {Orszag}(1999)}]{Bender:1999box}%
  \BibitemOpen
  \bibfield  {author} {\bibinfo {author} {\bibfnamefont {C.~M.}\ \bibnamefont
  {Bender}}\ and\ \bibinfo {author} {\bibfnamefont {S.~A.}\ \bibnamefont
  {Orszag}},\ }\href {https://doi.org/10.1007/978-1-4757-3069-2} {\emph
  {\bibinfo {title} {{Advanced Mathematical Methods for Scientists and
  Engineers I}}}}\ (\bibinfo  {publisher} {Springer},\ \bibinfo {year}
  {1999})\BibitemShut {NoStop}%
\bibitem [{\citenamefont {Smirnov}(2002)}]{Smirnov:2002pj}%
  \BibitemOpen
  \bibfield  {author} {\bibinfo {author} {\bibfnamefont {V.~A.}\ \bibnamefont
  {Smirnov}},\ }\bibfield  {title} {\bibinfo {title} {{Applied asymptotic
  expansions in momenta and masses}},\ }\href@noop {} {\bibfield  {journal}
  {\bibinfo  {journal} {Springer Tracts Mod. Phys.}\ }\textbf {\bibinfo
  {volume} {177}},\ \bibinfo {pages} {1} (\bibinfo {year} {2002})}\BibitemShut
  {NoStop}%
\bibitem [{\citenamefont {Smirnov}(2012)}]{Smirnov:2012gma}%
  \BibitemOpen
  \bibfield  {author} {\bibinfo {author} {\bibfnamefont {V.~A.}\ \bibnamefont
  {Smirnov}},\ }\href {https://doi.org/10.1007/978-3-642-34886-0} {\emph
  {\bibinfo {title} {{Analytic tools for Feynman integrals}}}},\ \bibinfo
  {series} {Springer Tracts Mod. Phys.}, Vol.\ \bibinfo {volume} {250}\
  (\bibinfo  {publisher} {Springer},\ \bibinfo {year} {2012})\BibitemShut
  {NoStop}%
\bibitem [{\citenamefont {Spira}(2017)}]{Spira:2016ztx}%
  \BibitemOpen
  \bibfield  {author} {\bibinfo {author} {\bibfnamefont {M.}~\bibnamefont
  {Spira}},\ }\bibfield  {title} {\bibinfo {title} {{Higgs Boson Production and
  Decay at Hadron Colliders}},\ }\href
  {https://doi.org/10.1016/j.ppnp.2017.04.001} {\bibfield  {journal} {\bibinfo
  {journal} {Prog. Part. Nucl. Phys.}\ }\textbf {\bibinfo {volume} {95}},\
  \bibinfo {pages} {98} (\bibinfo {year} {2017})},\ \Eprint
  {https://arxiv.org/abs/1612.07651} {arXiv:1612.07651 [hep-ph]} \BibitemShut
  {NoStop}%
\bibitem [{\citenamefont {Denner}\ and\ \citenamefont
  {Dittmaier}(2020)}]{Denner:2019vbn}%
  \BibitemOpen
  \bibfield  {author} {\bibinfo {author} {\bibfnamefont {A.}~\bibnamefont
  {Denner}}\ and\ \bibinfo {author} {\bibfnamefont {S.}~\bibnamefont
  {Dittmaier}},\ }\bibfield  {title} {\bibinfo {title} {{Electroweak Radiative
  Corrections for Collider Physics}},\ }\href
  {https://doi.org/10.1016/j.physrep.2020.04.001} {\bibfield  {journal}
  {\bibinfo  {journal} {Phys. Rept.}\ }\textbf {\bibinfo {volume} {864}},\
  \bibinfo {pages} {1} (\bibinfo {year} {2020})},\ \Eprint
  {https://arxiv.org/abs/1912.06823} {arXiv:1912.06823 [hep-ph]} \BibitemShut
  {NoStop}%
\bibitem [{\citenamefont {Heinrich}(2021)}]{Heinrich:2020ybq}%
  \BibitemOpen
  \bibfield  {author} {\bibinfo {author} {\bibfnamefont {G.}~\bibnamefont
  {Heinrich}},\ }\bibfield  {title} {\bibinfo {title} {{Collider Physics at the
  Precision Frontier}},\ }\href {https://doi.org/10.1016/j.physrep.2021.03.006}
  {\bibfield  {journal} {\bibinfo  {journal} {Phys. Rept.}\ }\textbf {\bibinfo
  {volume} {922}},\ \bibinfo {pages} {1} (\bibinfo {year} {2021})},\ \Eprint
  {https://arxiv.org/abs/2009.00516} {arXiv:2009.00516 [hep-ph]} \BibitemShut
  {NoStop}%
\bibitem [{\citenamefont {Henn}(2015)}]{Henn:2014qga}%
  \BibitemOpen
  \bibfield  {author} {\bibinfo {author} {\bibfnamefont {J.~M.}\ \bibnamefont
  {Henn}},\ }\bibfield  {title} {\bibinfo {title} {{Lectures on differential
  equations for Feynman integrals}},\ }\href
  {https://doi.org/10.1088/1751-8113/48/15/153001} {\bibfield  {journal}
  {\bibinfo  {journal} {J. Phys. A}\ }\textbf {\bibinfo {volume} {48}},\
  \bibinfo {pages} {153001} (\bibinfo {year} {2015})},\ \Eprint
  {https://arxiv.org/abs/1412.2296} {arXiv:1412.2296 [hep-ph]} \BibitemShut
  {NoStop}%
\bibitem [{\citenamefont {Abreu}\ \emph {et~al.}(2022)\citenamefont {Abreu},
  \citenamefont {Britto},\ and\ \citenamefont {Duhr}}]{Abreu:2022mfk}%
  \BibitemOpen
  \bibfield  {author} {\bibinfo {author} {\bibfnamefont {S.}~\bibnamefont
  {Abreu}}, \bibinfo {author} {\bibfnamefont {R.}~\bibnamefont {Britto}},\ and\
  \bibinfo {author} {\bibfnamefont {C.}~\bibnamefont {Duhr}},\ }\bibfield
  {title} {\bibinfo {title} {{The SAGEX review on scattering amplitudes Chapter
  3: Mathematical structures in Feynman integrals}},\ }\href
  {https://doi.org/10.1088/1751-8121/ac87de} {\bibfield  {journal} {\bibinfo
  {journal} {J. Phys. A}\ }\textbf {\bibinfo {volume} {55}},\ \bibinfo {pages}
  {443004} (\bibinfo {year} {2022})},\ \Eprint
  {https://arxiv.org/abs/2203.13014} {arXiv:2203.13014 [hep-th]} \BibitemShut
  {NoStop}%
\bibitem [{\citenamefont {Liu}\ \emph {et~al.}(2018)\citenamefont {Liu},
  \citenamefont {Ma},\ and\ \citenamefont {Wang}}]{Liu:2017jxz}%
  \BibitemOpen
  \bibfield  {author} {\bibinfo {author} {\bibfnamefont {X.}~\bibnamefont
  {Liu}}, \bibinfo {author} {\bibfnamefont {Y.-Q.}\ \bibnamefont {Ma}},\ and\
  \bibinfo {author} {\bibfnamefont {C.-Y.}\ \bibnamefont {Wang}},\ }\bibfield
  {title} {\bibinfo {title} {{A Systematic and Efficient Method to Compute
  Multi-loop Master Integrals}},\ }\href
  {https://doi.org/10.1016/j.physletb.2018.02.026} {\bibfield  {journal}
  {\bibinfo  {journal} {Phys. Lett. B}\ }\textbf {\bibinfo {volume} {779}},\
  \bibinfo {pages} {353} (\bibinfo {year} {2018})},\ \Eprint
  {https://arxiv.org/abs/1711.09572} {arXiv:1711.09572 [hep-ph]} \BibitemShut
  {NoStop}%
\bibitem [{\citenamefont {Liu}\ and\ \citenamefont {Ma}(2023)}]{Liu:2022chg}%
  \BibitemOpen
  \bibfield  {author} {\bibinfo {author} {\bibfnamefont {X.}~\bibnamefont
  {Liu}}\ and\ \bibinfo {author} {\bibfnamefont {Y.-Q.}\ \bibnamefont {Ma}},\
  }\bibfield  {title} {\bibinfo {title} {{AMFlow: A Mathematica package for
  Feynman integrals computation via auxiliary mass flow}},\ }\href
  {https://doi.org/10.1016/j.cpc.2022.108565} {\bibfield  {journal} {\bibinfo
  {journal} {Comput. Phys. Commun.}\ }\textbf {\bibinfo {volume} {283}},\
  \bibinfo {pages} {108565} (\bibinfo {year} {2023})},\ \Eprint
  {https://arxiv.org/abs/2201.11669} {arXiv:2201.11669 [hep-ph]} \BibitemShut
  {NoStop}%
\bibitem [{\citenamefont {Beneke}\ and\ \citenamefont
  {Smirnov}(1998)}]{Beneke:1997zp}%
  \BibitemOpen
  \bibfield  {author} {\bibinfo {author} {\bibfnamefont {M.}~\bibnamefont
  {Beneke}}\ and\ \bibinfo {author} {\bibfnamefont {V.~A.}\ \bibnamefont
  {Smirnov}},\ }\bibfield  {title} {\bibinfo {title} {{Asymptotic expansion of
  Feynman integrals near threshold}},\ }\href
  {https://doi.org/10.1016/S0550-3213(98)00138-2} {\bibfield  {journal}
  {\bibinfo  {journal} {Nucl. Phys. B}\ }\textbf {\bibinfo {volume} {522}},\
  \bibinfo {pages} {321} (\bibinfo {year} {1998})},\ \Eprint
  {https://arxiv.org/abs/hep-ph/9711391} {arXiv:hep-ph/9711391} \BibitemShut
  {NoStop}%
\bibitem [{\citenamefont {Jantzen}(2011)}]{Jantzen:2011nz}%
  \BibitemOpen
  \bibfield  {author} {\bibinfo {author} {\bibfnamefont {B.}~\bibnamefont
  {Jantzen}},\ }\bibfield  {title} {\bibinfo {title} {{Foundation and
  generalization of the expansion by regions}},\ }\href
  {https://doi.org/10.1007/JHEP12(2011)076} {\bibfield  {journal} {\bibinfo
  {journal} {JHEP}\ }\textbf {\bibinfo {volume} {12}},\ \bibinfo {pages}
  {076}},\ \Eprint {https://arxiv.org/abs/1111.2589} {arXiv:1111.2589 [hep-ph]}
  \BibitemShut {NoStop}%
\bibitem [{\citenamefont {Smirnov}(2021)}]{Smirnov:2021dkb}%
  \BibitemOpen
  \bibfield  {author} {\bibinfo {author} {\bibfnamefont {V.~A.}\ \bibnamefont
  {Smirnov}},\ }\bibfield  {title} {\bibinfo {title} {{Expansion by Regions: An
  Overview}},\ }in\ \href {https://doi.org/10.1007/978-3-030-80219-6_18} {\emph
  {\bibinfo {booktitle} {{Anti-Differentiation and the Calculation of Feynman
  Amplitudes}}}}\ (\bibinfo  {publisher} {Springer},\ \bibinfo {year} {2021})\
  pp.\ \bibinfo {pages} {487--499},\ \Eprint {https://arxiv.org/abs/2406.11475}
  {arXiv:2406.11475 [hep-th]} \BibitemShut {NoStop}%
\bibitem [{\citenamefont {Semenova}\ \emph {et~al.}(2019)\citenamefont
  {Semenova}, \citenamefont {Smirnov},\ and\ \citenamefont
  {Smirnov}}]{Semenova:2018cwy}%
  \BibitemOpen
  \bibfield  {author} {\bibinfo {author} {\bibfnamefont {T.~Y.}\ \bibnamefont
  {Semenova}}, \bibinfo {author} {\bibfnamefont {A.~V.}\ \bibnamefont
  {Smirnov}},\ and\ \bibinfo {author} {\bibfnamefont {V.~A.}\ \bibnamefont
  {Smirnov}},\ }\bibfield  {title} {\bibinfo {title} {{On the status of
  expansion by regions}},\ }\href
  {https://doi.org/10.1140/epjc/s10052-019-6653-3} {\bibfield  {journal}
  {\bibinfo  {journal} {Eur. Phys. J. C}\ }\textbf {\bibinfo {volume} {79}},\
  \bibinfo {pages} {136} (\bibinfo {year} {2019})},\ \Eprint
  {https://arxiv.org/abs/1809.04325} {arXiv:1809.04325 [hep-th]} \BibitemShut
  {NoStop}%
\bibitem [{\citenamefont {Poldaru}(2026)}]{Poldaru:2026qbj}%
  \BibitemOpen
  \bibfield  {author} {\bibinfo {author} {\bibfnamefont {A.}~\bibnamefont
  {Poldaru}},\ }\bibfield  {title} {\bibinfo {title} {{Expansion by Regions
  Derivation from the Mellin Transform}},\ }\Eprint
  {https://arxiv.org/abs/2607.26291} {arXiv:2607.26291 [hep-ph]}  (\bibinfo
  {year} {2026})\BibitemShut {NoStop}%
\bibitem [{\citenamefont {Manohar}(2020)}]{Manohar:2018aog}%
  \BibitemOpen
  \bibfield  {author} {\bibinfo {author} {\bibfnamefont {A.~V.}\ \bibnamefont
  {Manohar}},\ }\bibfield  {title} {\bibinfo {title} {{Introduction to
  Effective Field Theories}},\ }\bibfield  {journal} {\bibinfo  {journal} {Les
  Houches Lect. Notes}\ }\textbf {\bibinfo {volume} {108}},\ \href
  {https://doi.org/10.1093/oso/9780198855743.003.0002}
  {10.1093/oso/9780198855743.003.0002} (\bibinfo {year} {2020}),\ \Eprint
  {https://arxiv.org/abs/1804.05863} {arXiv:1804.05863 [hep-ph]} \BibitemShut
  {NoStop}%
\bibitem [{\citenamefont {Pineda}(2012)}]{Pineda:2011dg}%
  \BibitemOpen
  \bibfield  {author} {\bibinfo {author} {\bibfnamefont {A.}~\bibnamefont
  {Pineda}},\ }\bibfield  {title} {\bibinfo {title} {{Review of Heavy
  Quarkonium at weak coupling}},\ }\href
  {https://doi.org/10.1016/j.ppnp.2012.01.038} {\bibfield  {journal} {\bibinfo
  {journal} {Prog. Part. Nucl. Phys.}\ }\textbf {\bibinfo {volume} {67}},\
  \bibinfo {pages} {735} (\bibinfo {year} {2012})},\ \Eprint
  {https://arxiv.org/abs/1111.0165} {arXiv:1111.0165 [hep-ph]} \BibitemShut
  {NoStop}%
\bibitem [{\citenamefont {Becher}\ \emph {et~al.}(2015)\citenamefont {Becher},
  \citenamefont {Broggio},\ and\ \citenamefont {Ferroglia}}]{Becher:2014oda}%
  \BibitemOpen
  \bibfield  {author} {\bibinfo {author} {\bibfnamefont {T.}~\bibnamefont
  {Becher}}, \bibinfo {author} {\bibfnamefont {A.}~\bibnamefont {Broggio}},\
  and\ \bibinfo {author} {\bibfnamefont {A.}~\bibnamefont {Ferroglia}},\ }\href
  {https://doi.org/10.1007/978-3-319-14848-9} {\emph {\bibinfo {title}
  {{Introduction to Soft-Collinear Effective Theory}}}},\ \bibinfo {series}
  {Lect. Notes Phys.}, Vol.\ \bibinfo {volume} {896}\ (\bibinfo  {publisher}
  {Springer},\ \bibinfo {year} {2015})\ \Eprint
  {https://arxiv.org/abs/1410.1892} {arXiv:1410.1892 [hep-ph]} \BibitemShut
  {NoStop}%
\bibitem [{\citenamefont {Porto}(2016)}]{Porto:2016pyg}%
  \BibitemOpen
  \bibfield  {author} {\bibinfo {author} {\bibfnamefont {R.~A.}\ \bibnamefont
  {Porto}},\ }\bibfield  {title} {\bibinfo {title} {{The effective field
  theorist{\textquoteright}s approach to gravitational dynamics}},\ }\href
  {https://doi.org/10.1016/j.physrep.2016.04.003} {\bibfield  {journal}
  {\bibinfo  {journal} {Phys. Rept.}\ }\textbf {\bibinfo {volume} {633}},\
  \bibinfo {pages} {1} (\bibinfo {year} {2016})},\ \Eprint
  {https://arxiv.org/abs/1601.04914} {arXiv:1601.04914 [hep-th]} \BibitemShut
  {NoStop}%
\bibitem [{\citenamefont {Bjerrum-Bohr}\ \emph {et~al.}(2022)\citenamefont
  {Bjerrum-Bohr}, \citenamefont {Damgaard}, \citenamefont {Plante},\ and\
  \citenamefont {Vanhove}}]{Bjerrum-Bohr:2022blt}%
  \BibitemOpen
  \bibfield  {author} {\bibinfo {author} {\bibfnamefont {N.~E.~J.}\
  \bibnamefont {Bjerrum-Bohr}}, \bibinfo {author} {\bibfnamefont {P.~H.}\
  \bibnamefont {Damgaard}}, \bibinfo {author} {\bibfnamefont {L.}~\bibnamefont
  {Plante}},\ and\ \bibinfo {author} {\bibfnamefont {P.}~\bibnamefont
  {Vanhove}},\ }\bibfield  {title} {\bibinfo {title} {{The SAGEX review on
  scattering amplitudes Chapter 13: Post-Minkowskian expansion from scattering
  amplitudes}},\ }\href {https://doi.org/10.1088/1751-8121/ac7a78} {\bibfield
  {journal} {\bibinfo  {journal} {J. Phys. A}\ }\textbf {\bibinfo {volume}
  {55}},\ \bibinfo {pages} {443014} (\bibinfo {year} {2022})},\ \Eprint
  {https://arxiv.org/abs/2203.13024} {arXiv:2203.13024 [hep-th]} \BibitemShut
  {NoStop}%
\bibitem [{\citenamefont {Buonanno}\ \emph {et~al.}(2022)\citenamefont
  {Buonanno}, \citenamefont {Khalil}, \citenamefont {O'Connell}, \citenamefont
  {Roiban}, \citenamefont {Solon},\ and\ \citenamefont
  {Zeng}}]{Buonanno:2022pgc}%
  \BibitemOpen
  \bibfield  {author} {\bibinfo {author} {\bibfnamefont {A.}~\bibnamefont
  {Buonanno}}, \bibinfo {author} {\bibfnamefont {M.}~\bibnamefont {Khalil}},
  \bibinfo {author} {\bibfnamefont {D.}~\bibnamefont {O'Connell}}, \bibinfo
  {author} {\bibfnamefont {R.}~\bibnamefont {Roiban}}, \bibinfo {author}
  {\bibfnamefont {M.~P.}\ \bibnamefont {Solon}},\ and\ \bibinfo {author}
  {\bibfnamefont {M.}~\bibnamefont {Zeng}},\ }\bibfield  {title} {\bibinfo
  {title} {{Snowmass White Paper: Gravitational Waves and Scattering
  Amplitudes}},\ }in\ \href@noop {} {\emph {\bibinfo {booktitle} {{Snowmass
  2021}}}}\ (\bibinfo {year} {2022})\ \Eprint
  {https://arxiv.org/abs/2204.05194} {arXiv:2204.05194 [hep-th]} \BibitemShut
  {NoStop}%
\bibitem [{\citenamefont {Pak}\ and\ \citenamefont
  {Smirnov}(2011)}]{Pak:2010pt}%
  \BibitemOpen
  \bibfield  {author} {\bibinfo {author} {\bibfnamefont {A.}~\bibnamefont
  {Pak}}\ and\ \bibinfo {author} {\bibfnamefont {A.}~\bibnamefont {Smirnov}},\
  }\bibfield  {title} {\bibinfo {title} {{Geometric approach to asymptotic
  expansion of Feynman integrals}},\ }\href
  {https://doi.org/10.1140/epjc/s10052-011-1626-1} {\bibfield  {journal}
  {\bibinfo  {journal} {Eur. Phys. J. C}\ }\textbf {\bibinfo {volume} {71}},\
  \bibinfo {pages} {1626} (\bibinfo {year} {2011})},\ \Eprint
  {https://arxiv.org/abs/1011.4863} {arXiv:1011.4863 [hep-ph]} \BibitemShut
  {NoStop}%
\bibitem [{\citenamefont {Heinrich}\ \emph {et~al.}(2022)\citenamefont
  {Heinrich}, \citenamefont {Jahn}, \citenamefont {Jones}, \citenamefont
  {Kerner}, \citenamefont {Langer}, \citenamefont {Magerya}, \citenamefont
  {P{\"o}ldaru}, \citenamefont {Schlenk},\ and\ \citenamefont
  {Villa}}]{Heinrich:2021dbf}%
  \BibitemOpen
  \bibfield  {author} {\bibinfo {author} {\bibfnamefont {G.}~\bibnamefont
  {Heinrich}}, \bibinfo {author} {\bibfnamefont {S.}~\bibnamefont {Jahn}},
  \bibinfo {author} {\bibfnamefont {S.~P.}\ \bibnamefont {Jones}}, \bibinfo
  {author} {\bibfnamefont {M.}~\bibnamefont {Kerner}}, \bibinfo {author}
  {\bibfnamefont {F.}~\bibnamefont {Langer}}, \bibinfo {author} {\bibfnamefont
  {V.}~\bibnamefont {Magerya}}, \bibinfo {author} {\bibfnamefont
  {A.}~\bibnamefont {P{\"o}ldaru}}, \bibinfo {author} {\bibfnamefont
  {J.}~\bibnamefont {Schlenk}},\ and\ \bibinfo {author} {\bibfnamefont
  {E.}~\bibnamefont {Villa}},\ }\bibfield  {title} {\bibinfo {title}
  {{Expansion by regions with pySecDec}},\ }\href
  {https://doi.org/10.1016/j.cpc.2021.108267} {\bibfield  {journal} {\bibinfo
  {journal} {Comput. Phys. Commun.}\ }\textbf {\bibinfo {volume} {273}},\
  \bibinfo {pages} {108267} (\bibinfo {year} {2022})},\ \Eprint
  {https://arxiv.org/abs/2108.10807} {arXiv:2108.10807 [hep-ph]} \BibitemShut
  {NoStop}%
\bibitem [{\citenamefont {Gardi}\ \emph {et~al.}(2023)\citenamefont {Gardi},
  \citenamefont {Herzog}, \citenamefont {Jones}, \citenamefont {Ma},\ and\
  \citenamefont {Schlenk}}]{Gardi:2022khw}%
  \BibitemOpen
  \bibfield  {author} {\bibinfo {author} {\bibfnamefont {E.}~\bibnamefont
  {Gardi}}, \bibinfo {author} {\bibfnamefont {F.}~\bibnamefont {Herzog}},
  \bibinfo {author} {\bibfnamefont {S.}~\bibnamefont {Jones}}, \bibinfo
  {author} {\bibfnamefont {Y.}~\bibnamefont {Ma}},\ and\ \bibinfo {author}
  {\bibfnamefont {J.}~\bibnamefont {Schlenk}},\ }\bibfield  {title} {\bibinfo
  {title} {{The on-shell expansion: from Landau equations to the Newton
  polytope}},\ }\href {https://doi.org/10.1007/JHEP07(2023)197} {\bibfield
  {journal} {\bibinfo  {journal} {JHEP}\ }\textbf {\bibinfo {volume} {07}},\
  \bibinfo {pages} {197}},\ \Eprint {https://arxiv.org/abs/2211.14845}
  {arXiv:2211.14845 [hep-th]} \BibitemShut {NoStop}%
\bibitem [{\citenamefont {Ma}(2024)}]{Ma:2023hrt}%
  \BibitemOpen
  \bibfield  {author} {\bibinfo {author} {\bibfnamefont {Y.}~\bibnamefont
  {Ma}},\ }\bibfield  {title} {\bibinfo {title} {{Identifying regions in
  wide-angle scattering via graph-theoretical approaches}},\ }\href
  {https://doi.org/10.1007/JHEP09(2024)197} {\bibfield  {journal} {\bibinfo
  {journal} {JHEP}\ }\textbf {\bibinfo {volume} {09}},\ \bibinfo {pages}
  {197}},\ \Eprint {https://arxiv.org/abs/2312.14012} {arXiv:2312.14012
  [hep-ph]} \BibitemShut {NoStop}%
\bibitem [{\citenamefont {Gardi}\ \emph {et~al.}(2024)\citenamefont {Gardi},
  \citenamefont {Herzog}, \citenamefont {Jones},\ and\ \citenamefont
  {Ma}}]{Gardi:2024axt}%
  \BibitemOpen
  \bibfield  {author} {\bibinfo {author} {\bibfnamefont {E.}~\bibnamefont
  {Gardi}}, \bibinfo {author} {\bibfnamefont {F.}~\bibnamefont {Herzog}},
  \bibinfo {author} {\bibfnamefont {S.}~\bibnamefont {Jones}},\ and\ \bibinfo
  {author} {\bibfnamefont {Y.}~\bibnamefont {Ma}},\ }\bibfield  {title}
  {\bibinfo {title} {{Dissecting polytopes: Landau singularities and asymptotic
  expansions in 2 {\textrightarrow} 2 scattering}},\ }\href
  {https://doi.org/10.1007/JHEP08(2024)127} {\bibfield  {journal} {\bibinfo
  {journal} {JHEP}\ }\textbf {\bibinfo {volume} {08}},\ \bibinfo {pages}
  {127}},\ \Eprint {https://arxiv.org/abs/2407.13738} {arXiv:2407.13738
  [hep-th]} \BibitemShut {NoStop}%
\bibitem [{\citenamefont {Jantzen}\ \emph {et~al.}(2012)\citenamefont
  {Jantzen}, \citenamefont {Smirnov},\ and\ \citenamefont
  {Smirnov}}]{Jantzen:2012mw}%
  \BibitemOpen
  \bibfield  {author} {\bibinfo {author} {\bibfnamefont {B.}~\bibnamefont
  {Jantzen}}, \bibinfo {author} {\bibfnamefont {A.~V.}\ \bibnamefont
  {Smirnov}},\ and\ \bibinfo {author} {\bibfnamefont {V.~A.}\ \bibnamefont
  {Smirnov}},\ }\bibfield  {title} {\bibinfo {title} {{Expansion by regions:
  revealing potential and Glauber regions automatically}},\ }\href
  {https://doi.org/10.1140/epjc/s10052-012-2139-2} {\bibfield  {journal}
  {\bibinfo  {journal} {Eur. Phys. J. C}\ }\textbf {\bibinfo {volume} {72}},\
  \bibinfo {pages} {2139} (\bibinfo {year} {2012})},\ \Eprint
  {https://arxiv.org/abs/1206.0546} {arXiv:1206.0546 [hep-ph]} \BibitemShut
  {NoStop}%
\bibitem [{\citenamefont {Landshoff}(1974)}]{Landshoff:1974ew}%
  \BibitemOpen
  \bibfield  {author} {\bibinfo {author} {\bibfnamefont {P.~V.}\ \bibnamefont
  {Landshoff}},\ }\bibfield  {title} {\bibinfo {title} {{Model for elastic
  scattering at wide angle}},\ }\href
  {https://doi.org/10.1103/PhysRevD.10.1024} {\bibfield  {journal} {\bibinfo
  {journal} {Phys. Rev. D}\ }\textbf {\bibinfo {volume} {10}},\ \bibinfo
  {pages} {1024} (\bibinfo {year} {1974})}\BibitemShut {NoStop}%
\bibitem [{\citenamefont {Ananthanarayan}\ \emph {et~al.}(2019)\citenamefont
  {Ananthanarayan}, \citenamefont {Pal}, \citenamefont {Ramanan},\ and\
  \citenamefont {Sarkar}}]{Ananthanarayan:2018tog}%
  \BibitemOpen
  \bibfield  {author} {\bibinfo {author} {\bibfnamefont {B.}~\bibnamefont
  {Ananthanarayan}}, \bibinfo {author} {\bibfnamefont {A.}~\bibnamefont {Pal}},
  \bibinfo {author} {\bibfnamefont {S.}~\bibnamefont {Ramanan}},\ and\ \bibinfo
  {author} {\bibfnamefont {R.}~\bibnamefont {Sarkar}},\ }\bibfield  {title}
  {\bibinfo {title} {{Unveiling Regions in multi-scale Feynman Integrals using
  Singularities and Power Geometry}},\ }\href
  {https://doi.org/10.1140/epjc/s10052-019-6533-x} {\bibfield  {journal}
  {\bibinfo  {journal} {Eur. Phys. J. C}\ }\textbf {\bibinfo {volume} {79}},\
  \bibinfo {pages} {57} (\bibinfo {year} {2019})},\ \Eprint
  {https://arxiv.org/abs/1810.06270} {arXiv:1810.06270 [hep-ph]} \BibitemShut
  {NoStop}%
\bibitem [{\citenamefont {Landau}(1960)}]{Landau:1959fi}%
  \BibitemOpen
  \bibfield  {author} {\bibinfo {author} {\bibfnamefont {L.~D.}\ \bibnamefont
  {Landau}},\ }\bibfield  {title} {\bibinfo {title} {{On the Analytic
  Properties of Vertex Parts in Quantum Field Theory}},\ }\href
  {https://doi.org/10.1016/B978-0-08-010586-4.50103-6} {\bibfield  {journal}
  {\bibinfo  {journal} {Zh. Eksp. Teor. Fiz.}\ }\textbf {\bibinfo {volume}
  {37}},\ \bibinfo {pages} {62} (\bibinfo {year} {1960})}\BibitemShut {NoStop}%
\bibitem [{\citenamefont {Chen}\ \emph {et~al.}(2026)\citenamefont {Chen},
  \citenamefont {Gardi}, \citenamefont {Ma}, \citenamefont {Ma}, \citenamefont
  {Zhang},\ and\ \citenamefont {Zhu}}]{Chen:2026dnj}%
  \BibitemOpen
  \bibfield  {author} {\bibinfo {author} {\bibfnamefont {W.}~\bibnamefont
  {Chen}}, \bibinfo {author} {\bibfnamefont {E.}~\bibnamefont {Gardi}},
  \bibinfo {author} {\bibfnamefont {R.}~\bibnamefont {Ma}}, \bibinfo {author}
  {\bibfnamefont {Y.}~\bibnamefont {Ma}}, \bibinfo {author} {\bibfnamefont
  {Y.}~\bibnamefont {Zhang}},\ and\ \bibinfo {author} {\bibfnamefont
  {Z.}~\bibnamefont {Zhu}},\ }\bibfield  {title} {\bibinfo {title}
  {{Spacelike-Collinear Scattering by the Method of Regions}},\ }\Eprint
  {https://arxiv.org/abs/2607.15126} {arXiv:2607.15126 [hep-ph]}  (\bibinfo
  {year} {2026})\BibitemShut {NoStop}%
\bibitem [{\citenamefont {Gardi}(2026)}]{Gardi:2026mcx}%
  \BibitemOpen
  \bibfield  {author} {\bibinfo {author} {\bibfnamefont {E.}~\bibnamefont
  {Gardi}},\ }\bibfield  {title} {\bibinfo {title} {{Hidden Region Finder:
  asymptotic expansions of Feynman integrals in Minkowski space}},\ }\Eprint
  {https://arxiv.org/abs/2609.29442} {arXiv:2609.29442 [hep-ph]}  (\bibinfo
  {year} {2026})\BibitemShut {NoStop}%
\bibitem [{\citenamefont {Lee}\ and\ \citenamefont
  {Pomeransky}(2013)}]{Lee:2013hzt}%
  \BibitemOpen
  \bibfield  {author} {\bibinfo {author} {\bibfnamefont {R.~N.}\ \bibnamefont
  {Lee}}\ and\ \bibinfo {author} {\bibfnamefont {A.~A.}\ \bibnamefont
  {Pomeransky}},\ }\bibfield  {title} {\bibinfo {title} {{Critical points and
  number of master integrals}},\ }\href
  {https://doi.org/10.1007/JHEP11(2013)165} {\bibfield  {journal} {\bibinfo
  {journal} {JHEP}\ }\textbf {\bibinfo {volume} {11}},\ \bibinfo {pages}
  {165}},\ \Eprint {https://arxiv.org/abs/1308.6676} {arXiv:1308.6676 [hep-ph]}
  \BibitemShut {NoStop}%
\bibitem [{\citenamefont {Bitoun}\ \emph {et~al.}(2019)\citenamefont {Bitoun},
  \citenamefont {Bogner}, \citenamefont {Klausen},\ and\ \citenamefont
  {Panzer}}]{Bitoun:2017nre}%
  \BibitemOpen
  \bibfield  {author} {\bibinfo {author} {\bibfnamefont {T.}~\bibnamefont
  {Bitoun}}, \bibinfo {author} {\bibfnamefont {C.}~\bibnamefont {Bogner}},
  \bibinfo {author} {\bibfnamefont {R.~P.}\ \bibnamefont {Klausen}},\ and\
  \bibinfo {author} {\bibfnamefont {E.}~\bibnamefont {Panzer}},\ }\bibfield
  {title} {\bibinfo {title} {{Feynman integral relations from parametric
  annihilators}},\ }\href {https://doi.org/10.1007/s11005-018-1114-8}
  {\bibfield  {journal} {\bibinfo  {journal} {Lett. Math. Phys.}\ }\textbf
  {\bibinfo {volume} {109}},\ \bibinfo {pages} {497} (\bibinfo {year}
  {2019})},\ \Eprint {https://arxiv.org/abs/1712.09215} {arXiv:1712.09215
  [hep-th]} \BibitemShut {NoStop}%
\bibitem [{\citenamefont {Mastrolia}\ and\ \citenamefont
  {Mizera}(2019)}]{Mastrolia:2018uzb}%
  \BibitemOpen
  \bibfield  {author} {\bibinfo {author} {\bibfnamefont {P.}~\bibnamefont
  {Mastrolia}}\ and\ \bibinfo {author} {\bibfnamefont {S.}~\bibnamefont
  {Mizera}},\ }\bibfield  {title} {\bibinfo {title} {{Feynman Integrals and
  Intersection Theory}},\ }\href {https://doi.org/10.1007/JHEP02(2019)139}
  {\bibfield  {journal} {\bibinfo  {journal} {JHEP}\ }\textbf {\bibinfo
  {volume} {02}},\ \bibinfo {pages} {139}},\ \Eprint
  {https://arxiv.org/abs/1810.03818} {arXiv:1810.03818 [hep-th]} \BibitemShut
  {NoStop}%
\bibitem [{\citenamefont {Tarasov}(1996)}]{Tarasov:1996br}%
  \BibitemOpen
  \bibfield  {author} {\bibinfo {author} {\bibfnamefont {O.~V.}\ \bibnamefont
  {Tarasov}},\ }\bibfield  {title} {\bibinfo {title} {{Connection between
  Feynman integrals having different values of the space-time dimension}},\
  }\href {https://doi.org/10.1103/PhysRevD.54.6479} {\bibfield  {journal}
  {\bibinfo  {journal} {Phys. Rev. D}\ }\textbf {\bibinfo {volume} {54}},\
  \bibinfo {pages} {6479} (\bibinfo {year} {1996})},\ \Eprint
  {https://arxiv.org/abs/hep-th/9606018} {arXiv:hep-th/9606018} \BibitemShut
  {NoStop}%
\bibitem [{\citenamefont {Chetyrkin}\ and\ \citenamefont
  {Tkachov}(1981)}]{Chetyrkin:1981qh}%
  \BibitemOpen
  \bibfield  {author} {\bibinfo {author} {\bibfnamefont {K.~G.}\ \bibnamefont
  {Chetyrkin}}\ and\ \bibinfo {author} {\bibfnamefont {F.~V.}\ \bibnamefont
  {Tkachov}},\ }\bibfield  {title} {\bibinfo {title} {{Integration by parts:
  The algorithm to calculate $\beta$-functions in 4 loops}},\ }\href
  {https://doi.org/10.1016/0550-3213(81)90199-1} {\bibfield  {journal}
  {\bibinfo  {journal} {Nucl. Phys. B}\ }\textbf {\bibinfo {volume} {192}},\
  \bibinfo {pages} {159} (\bibinfo {year} {1981})}\BibitemShut {NoStop}%
\bibitem [{\citenamefont {Tkachov}(1981)}]{Tkachov:1981wb}%
  \BibitemOpen
  \bibfield  {author} {\bibinfo {author} {\bibfnamefont {F.~V.}\ \bibnamefont
  {Tkachov}},\ }\bibfield  {title} {\bibinfo {title} {{A theorem on analytical
  calculability of 4-loop renormalization group functions}},\ }\href
  {https://doi.org/10.1016/0370-2693(81)90288-4} {\bibfield  {journal}
  {\bibinfo  {journal} {Phys. Lett. B}\ }\textbf {\bibinfo {volume} {100}},\
  \bibinfo {pages} {65} (\bibinfo {year} {1981})}\BibitemShut {NoStop}%
\bibitem [{\citenamefont {Huh}(2013)}]{Huh:2013}%
  \BibitemOpen
  \bibfield  {author} {\bibinfo {author} {\bibfnamefont {J.}~\bibnamefont
  {Huh}},\ }\bibfield  {title} {\bibinfo {title} {{The maximum likelihood
  degree of a very affine variety}},\ }\href
  {https://doi.org/10.1112/S0010437X13007057} {\bibfield  {journal} {\bibinfo
  {journal} {Compos. Math.}\ }\textbf {\bibinfo {volume} {149}},\ \bibinfo
  {pages} {1245} (\bibinfo {year} {2013})},\ \Eprint
  {https://arxiv.org/abs/1207.0553} {arXiv:1207.0553 [math.AG]} \BibitemShut
  {NoStop}%
\bibitem [{\citenamefont {Hannesdottir}\ and\ \citenamefont
  {Mizera}(2023)}]{Hannesdottir:2022bmo}%
  \BibitemOpen
  \bibfield  {author} {\bibinfo {author} {\bibfnamefont {H.~S.}\ \bibnamefont
  {Hannesdottir}}\ and\ \bibinfo {author} {\bibfnamefont {S.}~\bibnamefont
  {Mizera}},\ }\href {https://doi.org/10.1007/978-3-031-18258-7} {\emph
  {\bibinfo {title} {{What is the i{\ensuremath{\varepsilon}} for the
  S-matrix?}}}},\ SpringerBriefs in Physics\ (\bibinfo  {publisher}
  {Springer},\ \bibinfo {year} {2023})\ \Eprint
  {https://arxiv.org/abs/2204.02988} {arXiv:2204.02988 [hep-th]} \BibitemShut
  {NoStop}%
\bibitem [{\citenamefont {Mizera}\ and\ \citenamefont
  {Pokraka}(2020)}]{Mizera:2019vvs}%
  \BibitemOpen
  \bibfield  {author} {\bibinfo {author} {\bibfnamefont {S.}~\bibnamefont
  {Mizera}}\ and\ \bibinfo {author} {\bibfnamefont {A.}~\bibnamefont
  {Pokraka}},\ }\bibfield  {title} {\bibinfo {title} {{From Infinity to Four
  Dimensions: Higher Residue Pairings and Feynman Integrals}},\ }\href
  {https://doi.org/10.1007/JHEP02(2020)159} {\bibfield  {journal} {\bibinfo
  {journal} {JHEP}\ }\textbf {\bibinfo {volume} {02}},\ \bibinfo {pages}
  {159}},\ \Eprint {https://arxiv.org/abs/1910.11852} {arXiv:1910.11852
  [hep-th]} \BibitemShut {NoStop}%
\bibitem [{\citenamefont {Brunello}\ \emph {et~al.}(2026)\citenamefont
  {Brunello}, \citenamefont {Chestnov},\ and\ \citenamefont
  {Page}}]{Brunello:2026vij}%
  \BibitemOpen
  \bibfield  {author} {\bibinfo {author} {\bibfnamefont {G.}~\bibnamefont
  {Brunello}}, \bibinfo {author} {\bibfnamefont {V.}~\bibnamefont {Chestnov}},\
  and\ \bibinfo {author} {\bibfnamefont {B.}~\bibnamefont {Page}},\ }\bibfield
  {title} {\bibinfo {title} {{Differential Equations for Feynman Integrals from
  Higher Residue Pairings}},\ }\Eprint {https://arxiv.org/abs/2611.32544}
  {arXiv:2611.32544 [hep-th]}  (\bibinfo {year} {2026})\BibitemShut {NoStop}%
\bibitem [{\citenamefont {Matsubara-Heo}\ \emph {et~al.}(2023)\citenamefont
  {Matsubara-Heo}, \citenamefont {Mizera},\ and\ \citenamefont
  {Telen}}]{Matsubara-Heo:2023ylc}%
  \BibitemOpen
  \bibfield  {author} {\bibinfo {author} {\bibfnamefont {S.-J.}\ \bibnamefont
  {Matsubara-Heo}}, \bibinfo {author} {\bibfnamefont {S.}~\bibnamefont
  {Mizera}},\ and\ \bibinfo {author} {\bibfnamefont {S.}~\bibnamefont
  {Telen}},\ }\bibfield  {title} {\bibinfo {title} {{Four lectures on Euler
  integrals}},\ }\href {https://doi.org/10.21468/SciPostPhysLectNotes.75}
  {\bibfield  {journal} {\bibinfo  {journal} {SciPost Phys. Lect. Notes}\
  }\textbf {\bibinfo {volume} {75}},\ \bibinfo {pages} {1} (\bibinfo {year}
  {2023})},\ \Eprint {https://arxiv.org/abs/2306.13578} {arXiv:2306.13578
  [math-ph]} \BibitemShut {NoStop}%
\bibitem [{\citenamefont {Lee}(2014{\natexlab{a}})}]{Lee:2013mka}%
  \BibitemOpen
  \bibfield  {author} {\bibinfo {author} {\bibfnamefont {R.~N.}\ \bibnamefont
  {Lee}},\ }\bibfield  {title} {\bibinfo {title} {{LiteRed 1.4: a powerful tool
  for reduction of multiloop integrals}},\ }\href
  {https://doi.org/10.1088/1742-6596/523/1/012059} {\bibfield  {journal}
  {\bibinfo  {journal} {J. Phys. Conf. Ser.}\ }\textbf {\bibinfo {volume}
  {523}},\ \bibinfo {pages} {012059} (\bibinfo {year} {2014}{\natexlab{a}})},\
  \Eprint {https://arxiv.org/abs/1310.1145} {arXiv:1310.1145 [hep-ph]}
  \BibitemShut {NoStop}%
\bibitem [{\citenamefont {Sturmfels}\ and\ \citenamefont
  {Stawinski}(2026)}]{Sturmfels:2026ypb}%
  \BibitemOpen
  \bibfield  {author} {\bibinfo {author} {\bibfnamefont {B.}~\bibnamefont
  {Sturmfels}}\ and\ \bibinfo {author} {\bibfnamefont {S.~F.}\ \bibnamefont
  {Stawinski}},\ }\bibfield  {title} {\bibinfo {title} {{Nonlinear Algebra of
  Feynman Integrands}},\ }\Eprint {https://arxiv.org/abs/2612.20760}
  {arXiv:2612.20760 [hep-th]}  (\bibinfo {year} {2026})\BibitemShut {NoStop}%
\bibitem [{\citenamefont {Breiding}\ and\ \citenamefont
  {Timme}(2018)}]{Breiding:2018}%
  \BibitemOpen
  \bibfield  {author} {\bibinfo {author} {\bibfnamefont {P.}~\bibnamefont
  {Breiding}}\ and\ \bibinfo {author} {\bibfnamefont {S.}~\bibnamefont
  {Timme}},\ }\bibfield  {title} {\bibinfo {title} {{HomotopyContinuation.jl: A
  Package for Homotopy Continuation in Julia}},\ }in\ \href
  {https://doi.org/10.1007/978-3-319-96418-8_54} {\emph {\bibinfo {booktitle}
  {{Mathematical Software -- ICMS 2018}}}},\ \bibinfo {series} {Lecture Notes
  in Computer Science}, Vol.\ \bibinfo {volume} {10931}\ (\bibinfo  {publisher}
  {Springer},\ \bibinfo {year} {2018})\ pp.\ \bibinfo {pages} {458--465},\
  \Eprint {https://arxiv.org/abs/1711.10911} {arXiv:1711.10911 [cs.MS]}
  \BibitemShut {NoStop}%
\bibitem [{\citenamefont {Agostini}\ \emph {et~al.}(2023)\citenamefont
  {Agostini}, \citenamefont {Brysiewicz}, \citenamefont {Fevola}, \citenamefont
  {K{\"u}hne}, \citenamefont {Sturmfels},\ and\ \citenamefont
  {Telen}}]{Agostini:2021rze}%
  \BibitemOpen
  \bibfield  {author} {\bibinfo {author} {\bibfnamefont {D.}~\bibnamefont
  {Agostini}}, \bibinfo {author} {\bibfnamefont {T.}~\bibnamefont
  {Brysiewicz}}, \bibinfo {author} {\bibfnamefont {C.}~\bibnamefont {Fevola}},
  \bibinfo {author} {\bibfnamefont {L.}~\bibnamefont {K{\"u}hne}}, \bibinfo
  {author} {\bibfnamefont {B.}~\bibnamefont {Sturmfels}},\ and\ \bibinfo
  {author} {\bibfnamefont {S.}~\bibnamefont {Telen}},\ }\bibfield  {title}
  {\bibinfo {title} {{Likelihood degenerations}},\ }\href
  {https://doi.org/10.1016/j.aim.2023.108863} {\bibfield  {journal} {\bibinfo
  {journal} {Adv. Math.}\ }\textbf {\bibinfo {volume} {414}},\ \bibinfo {pages}
  {108863} (\bibinfo {year} {2023})},\ \bibinfo {note} {with an appendix by T.
  Lam},\ \Eprint {https://arxiv.org/abs/2107.10518} {arXiv:2107.10518
  [math.AG]} \BibitemShut {NoStop}%
\bibitem [{\citenamefont {Ahlfors}(1979)}]{Ahlfors:1979}%
  \BibitemOpen
  \bibfield  {author} {\bibinfo {author} {\bibfnamefont {L.~V.}\ \bibnamefont
  {Ahlfors}},\ }\href@noop {} {\emph {\bibinfo {title} {{Complex Analysis: An
  Introduction to the Theory of Analytic Functions of One Complex
  Variable}}}},\ \bibinfo {edition} {3rd}\ ed.,\ International Series in Pure
  and Applied Mathematics\ (\bibinfo  {publisher} {McGraw-Hill},\ \bibinfo
  {address} {New York},\ \bibinfo {year} {1979})\BibitemShut {NoStop}%
\bibitem [{\citenamefont {Gambuti}\ \emph {et~al.}(2024)\citenamefont
  {Gambuti}, \citenamefont {Kosower}, \citenamefont {Novichkov},\ and\
  \citenamefont {Tancredi}}]{Gambuti:2023eqh}%
  \BibitemOpen
  \bibfield  {author} {\bibinfo {author} {\bibfnamefont {G.}~\bibnamefont
  {Gambuti}}, \bibinfo {author} {\bibfnamefont {D.~A.}\ \bibnamefont
  {Kosower}}, \bibinfo {author} {\bibfnamefont {P.~P.}\ \bibnamefont
  {Novichkov}},\ and\ \bibinfo {author} {\bibfnamefont {L.}~\bibnamefont
  {Tancredi}},\ }\bibfield  {title} {\bibinfo {title} {{Finite Feynman
  integrals}},\ }\href {https://doi.org/10.1103/PhysRevD.110.116026} {\bibfield
   {journal} {\bibinfo  {journal} {Phys. Rev. D}\ }\textbf {\bibinfo {volume}
  {110}},\ \bibinfo {pages} {116026} (\bibinfo {year} {2024})},\ \Eprint
  {https://arxiv.org/abs/2311.16907} {arXiv:2311.16907 [hep-ph]} \BibitemShut
  {NoStop}%
\bibitem [{\citenamefont {Parra-Martinez}\ \emph {et~al.}(2020)\citenamefont
  {Parra-Martinez}, \citenamefont {Ruf},\ and\ \citenamefont
  {Zeng}}]{Parra-Martinez:2020dzs}%
  \BibitemOpen
  \bibfield  {author} {\bibinfo {author} {\bibfnamefont {J.}~\bibnamefont
  {Parra-Martinez}}, \bibinfo {author} {\bibfnamefont {M.~S.}\ \bibnamefont
  {Ruf}},\ and\ \bibinfo {author} {\bibfnamefont {M.}~\bibnamefont {Zeng}},\
  }\bibfield  {title} {\bibinfo {title} {{Extremal black hole scattering at
  $\mathcal{O}(G^3)$: graviton dominance, eikonal exponentiation, and
  differential equations}},\ }\href {https://doi.org/10.1007/JHEP11(2020)023}
  {\bibfield  {journal} {\bibinfo  {journal} {JHEP}\ }\textbf {\bibinfo
  {volume} {11}},\ \bibinfo {pages} {023}},\ \Eprint
  {https://arxiv.org/abs/2005.04236} {arXiv:2005.04236 [hep-th]} \BibitemShut
  {NoStop}%
\bibitem [{\citenamefont {Lee}(2014{\natexlab{b}})}]{Lee:2014tja}%
  \BibitemOpen
  \bibfield  {author} {\bibinfo {author} {\bibfnamefont {R.~N.}\ \bibnamefont
  {Lee}},\ }\bibfield  {title} {\bibinfo {title} {{Modern techniques of
  multiloop calculations}},\ }in\ \href@noop {} {\emph {\bibinfo {booktitle}
  {{49th Rencontres de Moriond on QCD and High Energy Interactions}}}}\
  (\bibinfo {year} {2014})\ pp.\ \bibinfo {pages} {297--300},\ \Eprint
  {https://arxiv.org/abs/1405.5616} {arXiv:1405.5616 [hep-ph]} \BibitemShut
  {NoStop}%
\bibitem [{\citenamefont {Bertolini}\ \emph {et~al.}(2025)\citenamefont
  {Bertolini}, \citenamefont {Fontana},\ and\ \citenamefont
  {Peraro}}]{Bertolini:2025zud}%
  \BibitemOpen
  \bibfield  {author} {\bibinfo {author} {\bibfnamefont {G.}~\bibnamefont
  {Bertolini}}, \bibinfo {author} {\bibfnamefont {G.}~\bibnamefont {Fontana}},\
  and\ \bibinfo {author} {\bibfnamefont {T.}~\bibnamefont {Peraro}},\
  }\bibfield  {title} {\bibinfo {title} {{CALICO: Computing Annihilators from
  Linear Identities Constraining (differential) Operators}},\ }\href
  {https://doi.org/10.1007/JHEP10(2025)018} {\bibfield  {journal} {\bibinfo
  {journal} {JHEP}\ }\textbf {\bibinfo {volume} {10}},\ \bibinfo {pages}
  {018}},\ \Eprint {https://arxiv.org/abs/2506.13653} {arXiv:2506.13653
  [hep-ph]} \BibitemShut {NoStop}%
\bibitem [{\citenamefont {Coro}\ \emph {et~al.}(2026)\citenamefont {Coro},
  \citenamefont {Novichkov}, \citenamefont {Page},\ and\ \citenamefont
  {Song}}]{Coro:2025kha}%
  \BibitemOpen
  \bibfield  {author} {\bibinfo {author} {\bibfnamefont {F.}~\bibnamefont
  {Coro}}, \bibinfo {author} {\bibfnamefont {P.~P.}\ \bibnamefont {Novichkov}},
  \bibinfo {author} {\bibfnamefont {B.}~\bibnamefont {Page}},\ and\ \bibinfo
  {author} {\bibfnamefont {Q.}~\bibnamefont {Song}},\ }\bibfield  {title}
  {\bibinfo {title} {{Feynman integral reduction and Landau singularities}},\
  }\href {https://doi.org/10.1103/fbmy-g7tk} {\bibfield  {journal} {\bibinfo
  {journal} {Phys. Rev. D}\ }\textbf {\bibinfo {volume} {114}},\ \bibinfo
  {pages} {L031902} (\bibinfo {year} {2026})},\ \Eprint
  {https://arxiv.org/abs/2512.05869} {arXiv:2512.05869 [hep-th]} \BibitemShut
  {NoStop}%
\bibitem [{\citenamefont {Fevola}\ \emph {et~al.}(2024)\citenamefont {Fevola},
  \citenamefont {Mizera},\ and\ \citenamefont {Telen}}]{Fevola:2023fzn}%
  \BibitemOpen
  \bibfield  {author} {\bibinfo {author} {\bibfnamefont {C.}~\bibnamefont
  {Fevola}}, \bibinfo {author} {\bibfnamefont {S.}~\bibnamefont {Mizera}},\
  and\ \bibinfo {author} {\bibfnamefont {S.}~\bibnamefont {Telen}},\ }\bibfield
   {title} {\bibinfo {title} {{Principal Landau determinants}},\ }\href
  {https://doi.org/10.1016/j.cpc.2024.109278} {\bibfield  {journal} {\bibinfo
  {journal} {Comput. Phys. Commun.}\ }\textbf {\bibinfo {volume} {303}},\
  \bibinfo {pages} {109278} (\bibinfo {year} {2024})},\ \Eprint
  {https://arxiv.org/abs/2311.16219} {arXiv:2311.16219 [math-ph]} \BibitemShut
  {NoStop}%
\bibitem [{\citenamefont {Chestnov}\ \emph {et~al.}(2026)\citenamefont
  {Chestnov}, \citenamefont {Crisanti},\ and\ \citenamefont
  {Giroux}}]{Chestnov:2026mpo}%
  \BibitemOpen
  \bibfield  {author} {\bibinfo {author} {\bibfnamefont {V.}~\bibnamefont
  {Chestnov}}, \bibinfo {author} {\bibfnamefont {G.}~\bibnamefont {Crisanti}},\
  and\ \bibinfo {author} {\bibfnamefont {M.}~\bibnamefont {Giroux}},\
  }\bibfield  {title} {\bibinfo {title} {{Landau's Leviathans}},\ }\Eprint
  {https://arxiv.org/abs/2606.29612} {arXiv:2606.29612 [hep-th]}  (\bibinfo
  {year} {2026})\BibitemShut {NoStop}%
\bibitem [{\citenamefont {Crisanti}\ \emph {et~al.}(2026)\citenamefont
  {Crisanti}, \citenamefont {Lippstreu}, \citenamefont {McLeod},\ and\
  \citenamefont {Polackova}}]{Crisanti:2026cuf}%
  \BibitemOpen
  \bibfield  {author} {\bibinfo {author} {\bibfnamefont {G.}~\bibnamefont
  {Crisanti}}, \bibinfo {author} {\bibfnamefont {L.}~\bibnamefont {Lippstreu}},
  \bibinfo {author} {\bibfnamefont {A.~J.}\ \bibnamefont {McLeod}},\ and\
  \bibinfo {author} {\bibfnamefont {M.}~\bibnamefont {Polackova}},\ }\bibfield
  {title} {\bibinfo {title} {{DiscKosky: Efficient Genealogical Constraints
  from Sector-By-Sector Critical Point Counting}},\ }\Eprint
  {https://arxiv.org/abs/2610.40772} {arXiv:2610.40772 [hep-th]}  (\bibinfo
  {year} {2026})\BibitemShut {NoStop}%
\end{thebibliography}%

\end{document}